\documentclass[reprint, prl]{revtex4-2}
\usepackage[utf8]{inputenc}
\usepackage{amsmath}
\usepackage{commath}
\usepackage{mathtools}
\usepackage{hyperref}
\begin{document}
\title{Local Taub–NUT Space without Misner Strings: Causality and Thermodynamics}
\author{Mohamed Tharwat}
\email{oweg@aucegypt.edu}
\affiliation{\footnotesize \it Centre for Theoretical Physics, the British University in Egypt, El Sherouk City 11837, Egypt}
\author{Adel Awad} 
\email{a.awad@sci.asu.edu.eg}
\altaffiliation{\footnotesize \it Department of Physics, Faculty of Science, Ain Shams University, Cairo 11566, Egypt}
\affiliation{\footnotesize \it Centre for Theoretical Physics, the British University in Egypt, El Sherouk City 11837, Egypt}

\date{December 2026}
\begin{abstract}
In literature, Lorentzian Taub-NUT spaces are known for its string-like singularities as well as closed time-like curves (CTC). Here we propose a new local Taub-NUT spacetime that is free of Misner strings and has no CTC's. This spacetime is constructed by gluing two Taub-NUT spacetimes at the equator. Using the nut charge $N$ and potential $\Phi_{N}$ as a thermodynamic pair, we obtain consistent thermodynamics though realizing first law, Smarr relation and Gibbs-Duhem relation. This new spacetime has the same thermodynamics of the usual Taub-NUT solution since the all additional contributions in the action vanish.

\end{abstract}
\maketitle
The Taub-NUT spacetime has been a controversial solution since its discovery by Taub \cite{taub_empty_1951} and its subsequent formulation by Newman, Tumbrino, and Unti \cite{newman_emptyspace_1963}. The metric exhibits several peculiarities, including the presence of a string-like singularity\cite{misner_flatter_1963}, closed timelike curves (CTCs)(see \cite{clement_rehabilitating_2015} and references therein), and Komar' mass between the horizon and radial infinity, see for example \cite{abbasvandi_thermodynamics_2021,awad_lorentzian_2022,bordo_misner_2019,bonnor_new_1969}. These features invoked contrasting interpretations found in the literature \cite{dowker_nut_1974,bonnor_new_1969,misner_flatter_1963,clement_rehabilitating_2015}, as well as various approaches to Taub-NUT thermodynamics \cite{albarqawy_dyonic_2025,awad_dyonic_2023,awad_lorentzian_2022,abbasvandi_thermodynamics_2021,ballon_bordo_thermodynamics_2020,bordo_first_2019,bordo_misner_2019,bordo_taub-nut_2021,bordo_thermodynamics_2019,chen_general_2019,frodden_first_2022,frodden_thermodynamics_2026,hennigar_thermodynamics_2019,wu_consistent_2023,wu_two-horizon_2026,wu_multihair_2026,tharwat_dyonic_2024,rodriguez_first_2021,durka_first_2022,galtsov_charged_2026,galtsov_gravielectric_2026,galtsov_taub-nut_2026,manko_physical_2005,tharwat_kerr-nut_2026,corral_electric-magnetic_2024,corral_nonconformally_2026}.

Our understanding of the metric has been largely shaped by the works of Misner, Bonnor, and Dowker. Misner provided one of the first approaches \cite{misner_flatter_1963}, which focused on the peculiarities associated with the time coordinate. He showed that the coordinate becomes singular along at least one of the polar axes. These wire-like singularities later came to be known as Misner strings. To remedy this singular behavior, he used two coordinate patches whose adoption necessitates a periodic time coordinate. Bonnor presented a different perspective, arguing that these strings are singular, massless sources of angular momentum \cite{bonnor_new_1969}. In this interpretation, the singularity exhibited by the metric is regarded as a physical source rather than some defect that needs to be removed. Dowker's work mainly concerned the interpretation of the metric as a gravitational dyon \cite{dowker_nut_1974}. This interpretation draws a close analogy between the Dirac string and its associated magnetic monopole, on the one hand, and the Misner strings and the NUT parameter, acting as a gravitomagnetic source, on the other.

More recently, Cl\'ement et al. alleviated some of the concerns associated with the existence of these strings \cite{clement_rehabilitating_2015}. They showed that while there are closed timelike curves in the vicinity of the strings, none of these curves are indeed causal. This approach keeps the maximal extension of the spacetime possible, which is not possible when Misner's periodicity is imposed. 

In addition to the issues presented above, the Komar' mass has been a source of confusion. The Taub-NUT solution is a vacuum solution, so it is natural to expect the Komar fluxes at the horizon and at radial infinity to be equal. However, this is not the case. The usual remedy is to introduce tube-like surfaces surrounding the Misner strings as additional boundaries \cite{abbasvandi_thermodynamics_2021,awad_lorentzian_2022,awad_dyonic_2023,bordo_misner_2019,albarqawy_dyonic_2025,tharwat_dyonic_2024,bonnor_new_1969,bordo_first_2019,bordo_taub-nut_2021,bordo_thermodynamics_2019,ballon_bordo_thermodynamics_2020,hennigar_thermodynamics_2019,rodriguez_first_2021,durka_first_2022,chen_general_2019,frodden_first_2022,frodden_thermodynamics_2026,manko_physical_2005,tharwat_kerr-nut_2026}. This accounts for the discrepancy between the fluxes through the two surfaces, but it does not explain why this source does not appear on the right-hand side of the field equations!

In summary, there are three main problems associated with the Taub-NUT metric. Our aim in this letter is to present a metric that is locally Taub-NUT but is free from the above three problems. Specifically, the proposed solution contains no Misner strings and admits no closed timelike curves (CTCs) within the parameter range specified by \eqref{condition-rh-n}. Furthermore, for this spacetime a global time function can be defined, which pave the way for a global ADM Hamiltonian formulation. The discrepancy in the Komar mass fluxes is also explained, both for the proposed solution and for the Taub-NUT spacetime with Misner strings. Additionally, we established a consistent thermodynamics for the spacetime through deriving its thermodynamic properties and verifying Smarr' relation, Gibbs-Duhem relation and the first law.

We start with the Taub-NUT metric in its traditional form
\begin{equation}
\begin{aligned}
    ds^{2}=&-f(dt-2ng(\theta)d\phi)^{2}+\frac{1}{f}dr^{2}\\
    &+(r^{2}+n^{2})(d\theta^{2}+\sin^{2}{\theta}d\phi^{2}),
\end{aligned}
\end{equation}
where
\begin{equation}
    f=\frac{r^{2}-2mr-n^{2}}{r^{2}+n^{2}}.
\end{equation}
The function $g$ in the metric must be 
\[ g(\theta)=\pm \cos(\theta)+c, \] 
where, $0 \leq \theta \leq \pi$. The main idea of this work is to glue these two solutions at a constant-theta surface, i.e., the cone defined by $\theta=\theta_0$ to obtain a vacuum solution everywhere except at this surface, which is the junction surface. In this setup, $g$ must be written in terms of two step functions to switch sign. Since $g$ is a metric function that needs to be continuous at the junction. One can try the following form of g, which by construction is continuous at the junction
\begin{equation}\label{general-g}
    g=(\cos{\theta}-\cos{\theta_{0}})\left(\Theta(\theta-\theta_{0})-\Theta(\theta_{0}-\theta)\right)+c,
\end{equation}
where, $\Theta$ is the Heaviside step function. It is intriguing to learn that the resulted stress tensor is simple and its non-vanishing components are 
\begin{equation}\label{T_mu_nu-seems-to-vanish}
    T_{t\phi}=\frac{nf\sin{\theta_{0}}\delta(\theta-\theta_{0})}{4\pi\,(r^{2}+n^{2})},
    T_{\phi\phi}=-4ncT_{\phi t}.
\end{equation}

This is the surface stress tensor at the junction that compensates for the sign change of the $\cos{\theta}$ term. We will see later that it corresponds to a type IV stress tensor in Hawking-Ellis' classification.

In the following, we will see how $\theta_0$ and $c$ can be chosen so that spacetime has a globally well-behaved time coordinate. This is done by analyzing the normal to the set of hypersurfaces defined by $t=$constant outside the horizon. By writing the spacetime in terms of an orthonormal tetrad, we can solve for $\vert \nabla t\vert^{2}$ to get
\begin{equation}\label{Misner-Gradient-Spherical}
     \nabla_{\mu} t \nabla^{\mu} t=-\frac{1}{f}+\frac{4n^{2}g^{2}}{\sin^{2}\theta(r^{2}+n^{2})}.
\end{equation}
Whenever the RHS is negative, the normal to a $t=$constant hypersurface is strictly timelike. For the Taub-NUT spacetime, this is not the case \cite{misner_flatter_1963,clement_rehabilitating_2015}. Traditionally, the metric is chosen so that $g=0$ for either $\theta=0$ or $\theta=\pi$ where the value of $c$ is used to regulate its values along the axes. It is not possible to choose a single value for $c$ that sets $g=0$ along both axes. When the second term on the RHS dominates near an axis, the normal to hypersurfaces of constant $t$ is no longer timelike. Accordingly, the normal to hypersurfaces of constant $t$ can only be guaranteed to be timelike in the region surrounding one polar axis at most. Choosing two values of $c$ requires a periodic time coordinate which introduces closed timelike curves everywhere in the spacetime \cite{misner_flatter_1963}.

We use two patches in our treatment, but leave the value of $c$ unchanged a cross both patches to avoid a periodic time coordinate. The value of both $\theta_{0}$ and $c$ is dictated by the need to regularize the behavior of \eqref{Misner-Gradient-Spherical} at both poles. This forces us to set $c=1$ and $\cos{\theta_{0}}=0$, which implies an equatorial junction at $\theta_{0}=\frac{\pi}{2}$. Thus,
\begin{equation}
    g= \left(\Theta(\theta-\frac{\pi}{2})-\Theta(\frac{\pi}{2}-\theta)\right)\cos{\theta} +1.
\end{equation}

We plug this choice of $g$ into \eqref{Misner-Gradient-Spherical} to examine its behavior near both poles. Now near the north pole, i.e., for small equation $\theta$ \eqref{Misner-Gradient-Spherical} becomes 
\begin{equation}\label{grad-t-poles}
    \nabla_{\mu} t \nabla^{\mu} t=-\frac{1}{f}+\frac{n^{2}\theta^{2}}{(r^{2}+n^{2})}+O(\theta^4).
\end{equation}
It is easy to see that a similar result holds for the south pole. It is clear that the time coordinate is well-behaved sufficiently close to the poles and the spacetime has no Misner strings.

Although this is promising when compared to the Taub-NUT spacetime, it does not show that the normal to $t=$constant hypersurfaces is always timelike. To show that, we need to ensure that there exists a family of parameters for which the RHS in \eqref{Misner-Gradient-Spherical} is always negative for $f\geq 0$. Since the only positive contribution comes from the $\theta$-dependent term, let us compute the maximum value of this term. The maximum occurs at $\theta=\frac{\pi}{2}$ and corresponds to 
\begin{equation}\label{Misner-Gradient-max}
    \vert \nabla t\vert^{2}\Big\vert_{\theta=\frac{\pi}{2}}=-\frac{1}{f}+\frac{4n^{2}}{(r^{2}+n^{2})}.
\end{equation}

This can be solved to a condition on the value of the horizon radius $r_{h}$ and the nut parameter $n$, namely
\begin{equation}\label{condition-rh-n}
    r_{h}>\frac{|n|}{3} \sqrt{\frac{1}{3} \left(37-8 \sqrt{10}\right)} \simeq 0.65833 |n|.
\end{equation}
Notice that the outer horizon of the solution is 
\begin{equation}\label{outer-horizon}
    r_{h}=m+\sqrt{m^2+n^2},
\end{equation}
which means that the minimum possible horizon radius is $r_h=n$, as long as the mass is a non-negative quantity! Therefore, the above condition is satisfied everywhere outside the horizon. As a result, the normal to the hypersurfaces defined by $t=$constant is always timelike. This establishes that t is a global time function, thus, it is possible to locally foliate the spacetime outside the horizon using the time coordinate. This analysis guaranties a local preservation of causality.

To ensure the absence of CTC's, all spatial components of the metric must remain greater than or equal to zero outside the horizon radius. This ensures that the light cones do not tilt for $f>0$ in a manner that allows closed timelike curves. This is trivial for $g_{rr}$ and $g_{\theta\theta}$. For $g_{\phi\phi}$ we find the condition 
\begin{equation}
    \sin^{2}{\theta}(r^2+n^2)\geq4n^{2}fg^{2}.
\end{equation}
It is clear that this is satisfied at the horizon. For the region outside the horizon, one can rearrange the above expression to get  \begin{equation}
    \frac{1}{f}\geq\frac{4n^{2}g^{2}}{\sin^{2}{\theta}(r^{2}+n^{2})}.
\end{equation}
This is a less strict form of the previous condition needed to ensure that causality is locally preserved since the previous one took the form of a strict inequality. Therefore, there is no additional condition to equation \eqref{condition-rh-n} to ensure the that there are no CTC's in this spacetime. 

Furthermore, we present another way to show the absence of CTC's by analyzing the behavior of the ADM form of the metric, but we put this discussion in the appendix.

Now let us shift our focus towards analyzing the thermodynamics of this spacetime. Our first step is to calculate the on-shell gravitational action
\begin{equation}
 I=I_{EH}+I_{GH}=-\frac{1}{16\pi}\int_{M}\sqrt{-g}R-\frac{1}{8\pi}\int_{\partial M}\sqrt{-h}K.
\end{equation}
It is interesting to observe that it does not depend on $g$ or its derivatives.
One can expect two additional contributions to the gravitational action due to the above metric. The first is a matter source contribution from the trace of $T_{\mu\nu}$, but as we showed earlier this vanishes since $g_{\mu\nu}T^{\mu\nu}=0$. The second is a Gibbons-Hawking-like surface term evaluated at the equatorial junction denoted by $D^{2}(r_{h},\infty)$. Unlike the usual Gibbons-Hawking term, this term depends on the jump in extrinsic curvature $[K]$ across the boundary. This can be directly evaluated to show that
\begin{equation}
    \int_{D^{2}(r_{h},\infty)}\sqrt{-h}[K]=0.
\end{equation}
Consequently, the action is identical to that of the traditional Taub-NUT spacetime
\begin{equation}
    I=\beta\frac{m}{2}.
\end{equation}
The internal energy $U$ can be determined as in \cite{awad_lorentzian_2022} using the standard definition
\begin{equation}\label{Internal-Energy}
 U=\left\langle E \right\rangle =-\partial_{\beta}\ln Z=\partial_{\beta} I.
\end{equation}
The entropy is also given by the standard definition
\begin{equation}
    \partial_{\beta} I-I=S=\pi (r_{h}^{2}+n^{2}),
\end{equation}
which is equal to a quarter of the horizon's area
\begin{equation}
    S=\frac{A}{4}=\pi(r_{h}^{2}+n^{2}).
\end{equation}
The Helmholtz free energy is given by $F=\frac{I}{\beta}$ and satisfies the differential relation
\begin{equation}
    dF=-SdT+\Phi_{N}dN,
\end{equation}
where the nut charge $N$ and potential $\Phi_{N}$ are given by
\begin{equation}
    N=n, \hspace{0.9 cm} \Phi_{N}=\frac{-n}{2r_{h}}.
\end{equation}
The temperature is given by
\begin{equation}
    T=\frac{1}{\beta}=\frac{f^{'}}{4\pi}\Big\vert_{r=r_{h}}=\frac{1}{4\pi r_{h}}.
\end{equation}

Now let us discuss the last issue related to the Taub-NUT metric, which is concerned with the discrepancy between the Komar' fluxes at the horizon and radial infinity. Furthermore, we will use our metric to calculate a Komar-like mass and show that both the Smarr' relation and the first law are satisfied. The thermodynamic formalism here follows the nut charge definition introduced in \cite{awad_lorentzian_2022}. Using this choice of $g$ we calculate the non-vanishing components of the stress tensor \eqref{T_mu_nu-seems-to-vanish} which simplify to 
\begin{equation}\label{stress-tensor-equator}
    T_{t\phi}=T_{\phi t}=\frac{nf\delta(\theta-\frac{\pi}{2})}{4\pi \,(r^{2}+n^{2})},
    T_{\phi\phi}=-4nT_{t\phi}.
\end{equation}

Now, let us consider the effect of the equatorial matter on the mass Komar's integral, where we use the timelike Killing vector $\xi^{\mu}=\partial
_{t}$. Let us denote Komar mass flux at some radius $r_{i}$ by $M_{K_{r_{i}}}$, then using Ricci identity, $\nabla_{\mu}\nabla^{\mu}\xi^{\nu}=-R^{\nu}_{\mu}\xi^{\mu}$, one can write
\begin{equation}\label{Initial-integral}
M_{K_{r_{2}}}-M_{K_{r_{1}}}=-2\int_{\Sigma^{(3)}}T^{\nu}_{\mu}\xi^{\mu}d\Sigma^{(3)}_{\nu},
\end{equation}
where,
\begin{equation}\label{Mass-r}
    M_{K_{r_{i}}}=-\frac{1}{8\pi} \int_{S_{r_i}} *d\xi=m+2n^{2}\frac{r_{i}-m}{r^{2}_{i}+n^{2}}.
\end{equation}
Direct evaluation of the RHS yields 
\begin{equation}
    -2\int_{\Sigma^{(3)}}T^{\nu}_{\mu}\xi^{\mu}d\Sigma^{(3)}_{\nu}=2n^{2}\left(\frac{r_{2}-m}{r^{2}_{2}+n^{2}}-\frac{r_{1}-m}{r^{2}_{1}+n^{2}}\right).
\end{equation}

This shows that the difference in mass fluxes between two radii can be explained by the $T^{\nu}_{\mu}$ contribution. Namely, if $r_{1}=r_{h}$ and $r_{2}\rightarrow\infty$
\begin{equation}
M_{\infty}=M_{h}+M_{eq}=M_h+2N\Phi_N=m.
\end{equation}
In fact, the above formula guarantees the  cancellation between the difference between $M_h-M_{r_{i}}$ and $2N_{r_{i}}\Phi_{N_{r_{i}}}$ at any radius "$r_{i}$".
Now to derive the Smarr relation we have
\begin{equation}
M_{K_{r\rightarrow\infty}}=M_{K_{r_{h}}}-2\int_{\Sigma^{(3)}}T^{\nu}_{\mu}\xi^{\mu}d\Sigma^{(3)}_{\nu}.
\end{equation}
Evaluating both sides leads to the Smarr relation 
\begin{equation}
    M=2TS+2N\Phi_{N}.
\end{equation}
The internal energy defined through \eqref{Internal-Energy} can be obtained by subtracting $N\Phi_{N}$ from both sides, resulting in 
\begin{equation}
    U=M-N\Phi_N=2TS+N\Phi_{N}.
\end{equation}
The first law is given by 
\begin{equation}
    dU=TdS+\Phi_{N}dN.
\end{equation}
The Gibbs-Duhem relation is also satisfied
\begin{equation}
    \frac{I}{\beta}=M-TS-N\Phi_{N}.
\end{equation}

From the discussion above, one can anticipate that $d{\cal{K}}\neq 0$ where ${\cal{K}}=-\frac{1}{8\pi}*d\xi$. Now can we write the source term as an exterior derivative of some two form? Indeed, one can write 
\begin{equation}
    d{\cal{K}}+d{\cal{B}}=d {\Tilde{\cal{K}}}=0,
\end{equation}
where,
\begin{equation}
   {\cal{B}}=-\frac{n(r-m)}{2\pi (r^2+n^2)}\delta \,(\theta-\frac{\pi}{2})d\theta \wedge (dt+2ngd\phi).
\end{equation}
Now we have
\begin{equation}
  \int_{S_{r}} {\Tilde{\cal{K}}}=m,
\end{equation}
at any radius "r".
Now, calculating the total NUT charge using an integral over the dual two-form $d\xi$ gives zero, since the northern and southern hemisphere contributions exactly cancel each other! If one calculates an integral for $\star {\Tilde{\cal{K}}}$ instead of $d\xi$, the result is still zero, which ensures the vanishing of the globally conserved NUT charge. 

Although the global NUT charge vanishes, the matter distribution on the surface defined by the equator is controlled by the parameter "n", which now works as a hair for the solution! 

Another interesting fact is that the total angular momentum does not vanish and is proportional to "n m". But this charge does not contribute to the thermodynamics, since it has a vanishing angular velocity both at the  horizon and at infinity!
One might think to recover the traditional Taub-NUT metric by taking the limit where $\theta_{0}\rightarrow 0$, or $\theta_{0}\rightarrow \pi$. At first glance, this might lead to the traditional Taub-NUT metric and the vanishing of the stress tensor. However, a careful calculation leads to non-vanishing components for the mixed tensor $T^{\mu}_{\nu}$, which in turn contribute to the mass.

In this case, the form of $g$ defined in \eqref{general-g} can explain the Komar mass discrepancy when the junction is along the axis corresponding to a Misner string. In this case, the contribution to the RHS of \eqref{Initial-integral} persists for the traditional Taub-NUT metric. To show this, let's first calculate the contribution for arbitrary $\theta_{0}$ and $c$. The relevant component is
\begin{equation}
T^{t}_{t}=\frac{n^{2}gf\delta(\theta-\theta_{0})}{2\pi\sin{\theta}(r^{2}+n^{2})^{2}}.
\end{equation}
Now, the mass contribution at the junction surface is
\begin{equation}
\begin{aligned}
    M_{eq}=&-2\int_{\Sigma^{(3)}}T^{\nu}_{\mu}\xi^{\mu}d\Sigma^{(3)}_{\nu}=g(\theta_{0})\left(\Theta(\theta_0)-\Theta(\theta_{0}-\pi)\right)\\
    &\times 2n^{2}\left(\frac{r_{2}-m}{r^{2}_{2}+n^{2}}-\frac{r_{1}-m}{r^{2}_{1}+n^{2}}\right).
\end{aligned}
\end{equation}

As a concrete example, let us consider the Taub-NUT solution with a Misner string along the north pole. The assumption of a single string along the north axis implies $\theta_{0}=0$ and $g(\pi)=0$. The value of $c$ is determined by the condition $g(\pi)=0$ and corresponds to $c=2$. This results in 
\begin{equation}
\begin{aligned}
    M_{eq}=-2\int_{\Sigma^{(3)}}T^{\nu}_{\mu}\xi^{\mu}d\Sigma^{(3)}_{\nu}=&2n^{2}\left(\frac{r_{2}-m}{r^{2}_{2}+n^{2}}-\frac{r_{1}-m}{r^{2}_{1}+n^{2}}\right). 
\end{aligned}
\end{equation}

The above equation and equation \eqref{Initial-integral} show that the non vanishing component of the stress tensor can explain the mass discrepancy in the Komar integral calculation. It is important to mention here that the string and CTC problems are still there.

Now, if we go back to the equatorial case and compare it with the single string case discussed above, one can conclude that the presence of CTCs is indeed related to the topological NUT charge of the solution. The equatorial case possesses opposite nut parameters in each hemisphere, so the total NUT charge vanishes. When the Misner string is retained, the NUT charge does not vanish, which indicates a non-trivial fibration. If one considers solutions with one junction or interface, the Misner strings can only be removed when the global NUT charge is zero. Given that the disappearance of Misner strings is a necessary but not sufficient condition for the avoidance of CTCs, it would be necessary for the NUT charge to vanish to prevent the presence of CTCs.

We expect this relation to persist as the number of junctions increases. The interest in additional junctions arises from the need to describe the two-string case, or the $c=0$ case in the traditional metric, which requires two distinct junctions. The value $g$ is given by 
\begin{equation}
\begin{aligned}
    g=&-(\cos{\theta}+2)(\Theta(-\theta))+\cos{\theta}(\Theta(\theta)-\Theta(\theta-\pi))\\&-(\cos{\theta}-2)(\Theta(\theta-\pi))+c.
\end{aligned}
\end{equation}

In this letter, we introduce a locally Taub-NUT solution that is free from causal pathologies. Our approach benefits from the techniques used in the thin-shell formalism and allows us to shift the physical contributions present along the polar axes to the equator. This enables the foliation of the spacetime, rules out the presence of closed timelike curves for the family of parameters defined by \eqref{condition-rh-n} and removes the Misner strings. The formalism also explains and accounts for the discrepancy present in the flux associated with the Komar mass over spheres at different radial values. We showed that these physical contributions can be used to produce a consistent thermodynamic formulation for the spacetime. There are several ways in which this work could be expanded upon.

The addition of a second source of net angular momentum would be quite interesting. The presence of the Kerr rotation parameter will undoubtedly lead to more complex thermodynamics, where the analysis of the cross terms between both sources of rotation could help to further our understanding of the solution. 

The Taub-NUT solution has a discrepancy between the values of the electric and magnetic charges at the horizon and at infinity. This is traditionally resolved by attributing a distribution of charges to the Misner strings in an ad hoc manner. It is likely that the solution to the gauge potential which depends explicitly on $g$ will encode a singular distribution along the equator. 

It would be quite insightful to examine the application of this formalism to the Euclidean Taub-NUT solution. Analysis of the solution obtained by adding a time direction to create an analogous solution to the Kaluza-Klein monopole would be particularly useful.

\section{Acknowledgements}
The work of AA is partially supported by the Science, Technology \& Innovation Funding Authority (STDF) under grant number 50806.

The work of AA and MT is partially supported by the Science, Technology \& Innovation Funding Authority (STDF) under grant number 53090.
\bibliography{bib}
\appendix

\section{ADM decomposition and CTCs}
\noindent The ADM form of the metric is
\begin{equation}
    ds^{2}=-\frac{f\rho^{2}\sin^{2}{\theta}}{\Sigma}dt^{2}+\frac{dr^{2}}{f}+\rho^{2}d\theta^{2}
    +\Sigma\left(d\phi-\frac{2ngf}{\Sigma}dt\right)^{2},
\end{equation}
where $\rho^{2}=r^{2}+n^{2}$ and $\Sigma=\sin^{2}{\theta}\rho^{2}-4n^{2}g^{2}f$.

It was shown in \cite{clement_rehabilitating_2015} that the region containing closed timelike curves is restricted to the neighborhood(s) of the Misner string(s) where $\Sigma<0$. The cause of this becomes apparent when we consider the change in signature for $f>0$ in this case. When $\Sigma$ changes its sign from $+ve$ to $-ve$  the signature changes from $(-+++)$ to $(+++-)$. The enforcement of $\Sigma\geq0$ results in the same family of parameters defined in \eqref{condition-rh-n}. 

While \eqref{condition-rh-n} ensures that the metric is well-behaved near the equator, we have not shown that it is well-behaved at the poles where $\Sigma=0$. To do so, we examine the coefficient of $dt^{2}$ and the coefficient of the $dt$ term within the brackets. For $dt^{2}$, the $\rho^{2}\sin^{2}{\theta}$ term in $\Sigma$ dominates near the poles. Accordingly, the term behaves as 
\begin{equation}
    -\frac{f\rho^{2}\sin^{2}{\theta}}{\rho^{2}\sin^{2}{\theta}}dt^{2}=-fdt^{2}.
\end{equation}

We now turn our attention to the rightmost term. Expanding near the poles as in \eqref{grad-t-poles} results in
\begin{equation}
\rho^{2}\theta^{2}\left(d\phi-\frac{2nf\frac{\theta^{2}}{2}}{\rho^{2}\theta^{2}}dt\right)^{2}= \rho^{2}\theta^{2}\left(d\phi-\frac{nf}{\rho^{2}}dt\right)^{2}.
\end{equation}
It is clear that the coefficient of the $dt$ term is finite and vanishes at the poles since $\Sigma=0$.
\end{document}